\documentclass[twocolumn]{aastex631}

\usepackage{amsmath}
\usepackage{bm}
\graphicspath{{./}{figures/}}
\hypersetup{pdftitle={Pressure anisotropy and magnetic fields in neutron stars through gravitational waves},pdfauthor={Zhao-Wei Du and Xi-Long Fan}}

\shorttitle{Neutron Star Anisotropy and Magnetic Field}
\shortauthors{Du \& Fan}

\begin{document}

\title{Pressure anisotropy and magnetic fields in neutron stars through gravitational waves}

\author[0000-0002-4375-3737]{Zhao-Wei Du}
\affiliation{School of Physics Science and Technology, Wuhan University, No.299 Bayi Road, Wuhan, Hubei, China; xilong.fan@whu.edu.cn}

\author[0000-0002-8174-0128]{Xi-Long Fan}
\affiliation{School of Physics Science and Technology, Wuhan University, No.299 Bayi Road, Wuhan, Hubei, China; xilong.fan@whu.edu.cn}

\begin{abstract}
The internal physics of neutron stars remains poorly understood, particularly the effects of strong magnetic fields and pressure anisotropy. We derive orientation-dependent tidal equations for spherical stellar models, compare different equations of state (EoS), and analyze gravitational wave (GW) from binary neutron stars using Fisher information matrix and second-order Derivative Approximation for Likelihoods (doublet-DALI) methods. For SLy4 models with a magnetic field scale of $B_0=1.44\times10^{-2}\,\mathrm{km^{-1}}$ ($5\times 10^{17}~\rm G$), root-mean-square (RMS) fractional tidal deformability departures are 31\%–35\% over 1.2–1.6 solar masses. Across six EoSs, modified stars have lower compactness at fixed tidal deformability; for the representative parameter set $(\kappa,\eta,\gamma,b_0)=(0.35,0.15,1.6,0.5)$, the paired root-mean-square departures are about 10\%--12.5\% over $100\le\Lambda\le800$. For a fixed EoS, resolving pressure anisotropy and magnetic field effects inside neutron stars may require signal-to-noise ratios (SNRs) of 11–53 for modes dominated by the radial orientation (or 14–88 for those dominated by the transverse orientation). Combining GW observations across different binary masses with independent measure of compactness or radius may help disentangle the effects of internal physics from EoS uncertainties and provide further information about neutron star physics.

\end{abstract}


\section{Introduction}
\label{sec:intro}

Neutron stars are among the most extreme compact objects in the Universe. Their surface magnetic fields can reach $2.87\times10^{-5}\,\mathrm{km^{-1}}$, while the interior may sustain fields as large as $2.87\times10^{-2}\,\mathrm{km^{-1}}$; central densities exceed $\sim7.43\times10^{-4}\,\mathrm{km^{-2}}$ ($10^{15}\,\mathrm{g~cm^{-3}}$) \citep{1998A&A...335..969Y, 2014PhRvC..89d5805M, 2015RPPh...78k6901T}. These extreme conditions make neutron stars powerful engines for both electromagnetic (EM) and GW emission, especially in binary neutron star (BNS) mergers \citep{2017PhRvL.119p1101A, 2017ApJ...848L..14G, 2017Natur.551...67P, 2018NatCo...9..447Z, 2025ApJ...985...42D}, turning them into cosmic laboratories for physics beyond terrestrial reach. However, the interior physics of neutron stars, particularly the magnetic field structure, the degree of pressure anisotropy, and the equation of state, is not yet tightly constrained. Uncertainty persists because dense matter is difficult to describe beyond nuclear saturation density, and different interior models can produce similar observables. Constraining these properties would improve our understanding of neutron star radii, maximum masses, and tidal deformabilities.

Since terrestrial experiments cannot access such extreme densities, the study of neutron star physics is constrained predominantly by EM and GW observations. A particularly effective GW probe of the EoS is the mass--tidal deformability relation $M_{\rm NS}$--$\Lambda$, extracted from the tidal phase corrections in binary neutron star inspirals \citep{2008PhRvD..77b1502F, 2009PhRvD..79l4032R, 2018PhRvL.121i1102D}. The tidal deformability is the star's linear, quadrupolar response to an external tidal field \citep{2008ApJ...677.1216H}, reflecting the nature of the EoS and neutron star structure. The landmark event GW170817 illustrates the constraining power of tidal measurements. Its initial analysis gave $\Lambda_{1.4}\leq800$ ($\leq1400$ under a high spin prior) for a neutron star with $1.4~M_\odot$ \citep{2017PhRvL.119p1101A}, while subsequent analyses using refined waveform models and EoS constraints gave $\Lambda_{1.4} \approx 190_{-120}^{+390}$ (approximating an upper limit of $\sim 580$) \citep{2018PhRvL.121p1101A,2019PhRvX...9a1001A}.

Both pressure anisotropy and strong magnetic fields may play important roles in shaping neutron star structure and observables. Most analyses simply assume isotropic pressure, but many studies have argued that anisotropic stresses can arise naturally and may provide a more realistic description of compact star matter \citep{1972ARA&A..10..427R, 1974ApJ...188..657B, 1980PhRvD..22..807L, 1982PhRvD..26.1262B, 1993Ap&SS.201..191B, 1998NuPhB.531..478C}. A commonly adopted model is the Bowers \& Liang framework \citep{1974ApJ...188..657B}, which has motivated a broad literature  \citep{2011CQGra..28b5009H,2015PhRvD..91d4040F,2015PhRvD..91l3008Y,2019PhRvD..99j4072R,2021ApJ...922..149D}.

Magnetic fields can also influence neutron stars by modifying the effective stiffness of the EoS and by contributing additional stresses through the Lorentz force \citep{2000ApJ...537..351B, 2001ApJ...554..322C, 2010PhRvC..82b5804R, 2014PhRvC..89a5805C, 2015ChPhC..39a5101H, 2020EPJA...56....2K}. In particular, both the orientation and the magnitude of the magnetic field can significantly affect stellar properties \citep{2014PhRvD..90f3013C}.

From a modelling perspective, fully self-consistent equilibrium configurations of strongly magnetized neutron stars with an explicit field geometry generally require solving the coupled Einstein--Maxwell system in axisymmetry, and extensive numerical studies exist in this direction \citep{1995A&A...301..757B,2002PhRvD..66b3006O,2012MNRAS.427.3406F,2012PhRvD..86d4012Y,2011A&A...528A.101B,2014MNRAS.439.3541P}. Although such axisymmetric Einstein--Maxwell equilibria provide the most faithful description, they are technically and computationally expensive; therefore, complementary perturbative/approximate treatments have also been widely used to capture the leading magnetic corrections to otherwise spherical stellar models \citep{1999A&A...352..211K,2004ApJ...600..296I,2008MNRAS.385.2080C,2013MNRAS.434.1658M,2014PhRvC..89d5805M,2015MNRAS.447.3785C}. These approaches motivate the effective model used here, while also showing the need to assess the deformation omitted by a spherical treatment.

The combination of anisotropy and magnetic field thus remains a key uncertainty in neutron star interior physics. Several studies aim to infer the internal distributions of anisotropic pressure and magnetic fields in neutron stars \citep{2021ApJ...922..149D, 2024PhRvD.109b3027Z}. In particular, the magnetic field structure inside the crust may be linked to electromagnetic activity, such as fast radio bursts (FRBs) and short X-ray bursts \citep{2019MNRAS.488.5887S, 2019ApJ...879....4W, 2021ApJ...919...89Y, 2023MNRAS.526.2795T}. Attempts to constrain the magnetic field within the neutron star crust have primarily relied on electromagnetic observables, most notably quasi-periodic oscillations (QPOs) in soft gamma ray repeaters (SGRs) and thermal evolution modeling \textbf{\citep{2005ApJ...628L..53I, 2012MNRAS.421.2054G, 2013PhRvL.111u1102G, 2018MNRAS.476.4199G, 2008ApJ...673L.167A, 2013MNRAS.434.2362P}}. However, as GW detector sensitivity continues to improve, GWs offer a complementary, independent avenue for constraining the internal magnetic field distribution in neutron stars. It is therefore useful to examine both the GW signatures of these effects and their degeneracy with the EoS.

In this paper, our primary goal is to investigate how pressure anisotropy and magnetic fields change neutron star structure and how these changes could be tested with GW observations. In Section \ref{sec:tov}, we present the modified equilibrium equations and the orientation-dependent tidal equations. In Section \ref{sec:eos}, we discuss the $M$--$R$, $M$--$\Lambda$, and $C$--$\Lambda$ relations and compare the latter across six EoSs. In Section \ref{sec:snr}, we  connect the $M$--$\Lambda$ relation to the GW signal, compare local SNR estimates at fixed EoS, and examine degeneracies with the internal parameters and the EoS. We summarize the results in Section \ref{sec:conclusion}. All tabulated EoSs are obtained from the CompOSE database \citep{2015PPN....46..633T,2017RvMP...89a5007O,2022EPJA...58..221C}, with SLy4 \citep{1998NuPhA.635..231C,2009NuPhA.818...36D,2015PhRvC..92e5803G} as our primary EoS. Throughout the paper, we use geometrized units $G=c=1$, metric signature $(+,-,-,-)$, and the Gaussian electromagnetic convention $u_B=B^2/(8\pi)$.

\section{Modified Tolman--Oppenheimer--Volkoff (TOV) and tidal deformability}
\label{sec:tov}

\subsection{Modified TOV equations}
\label{subsec:mtov}
We assume that the nonrotating neutron star is described by a static, spherically symmetric spacetime. The metric is written as
\begin{equation}
\mathrm{d}s^2=e^{\nu(r)}\mathrm{d}t^2-e^{\lambda(r)}\mathrm{d}r^2-r^2\left(\mathrm{d}\theta^2+\sin^2\theta\,\mathrm{d}\phi^2\right),
\label{metric}
\end{equation}
where $\nu(r)$ and $\lambda(r)$ are functions of the radial coordinate $r$. The mass function $m(r)$ is defined by $e^{-\lambda(r)}=1-2m(r)/r$.

To include the magnetic field and pressure anisotropy, we construct the total energy--momentum tensor as \citep{2021ApJ...922..149D}
\begin{equation}
T^{\mu\nu}=T_m^{\mu\nu}+T_f^{\mu\nu},
\label{total em tensor}
\end{equation}
where $T_m^{\mu\nu}$ and $T_f^{\mu\nu}$ denote the matter and magnetic field contributions, respectively. We assume that the electric field vanishes in the rest frame of the fluid and neglect the contribution of matter magnetization \citep{2010PhRvC..82f5802F,2013NuPhA.898...43S}. Under these assumptions,
\begin{equation}
\begin{aligned}
T_m^{\mu\nu} &=(\rho+p_t)u^\mu u^\nu-p_tg^{\mu\nu}+(p_r-p_t)v^\mu v^\nu,\\
T_f^{\mu\nu} &=\frac{B^2}{4\pi}\left(u^\mu u^\nu-\frac12g^{\mu\nu}\right)-\frac{B^\mu B^\nu}{4\pi}.
\end{aligned}
\end{equation}
Here, $\rho$, $p_r$, and $p_t$ are the matter energy density, radial pressure, and tangential pressure, respectively. The magnetic field measured in the fluid rest frame is denoted by $B^\mu$, with $B^\mu u_\mu=0$ and $B^2=-B^\mu B_\mu$. For the static background,
\begin{equation}
u^\mu=e^{-\nu(r)/2}\delta^\mu{}_0,\qquad v^\mu=e^{-\lambda(r)/2}\delta^\mu{}_1,
\end{equation}
which satisfy $u_\mu u^\mu=1$, $v_\mu v^\mu=-1$, and $u_\mu v^\mu=0$.

In general, strong magnetic fields can deform neutron stars away from spherical symmetry and thereby modify their tidal response \citep{1999A&A...352..211K,2008MNRAS.385.2080C,2014PhRvC..89d5805M}. However, to the best of our knowledge, a fully self-consistent calculation of the tidal response of strongly magnetized, nonspherical neutron stars is not yet available. To explore the effects of strong magnetic fields within a tractable framework, we therefore adopt an effective spherical description of the magnetic stresses and consider two limiting orientations \citep{2014PhRvD..90f3013C}. In the radial-orientation-dominated (RO) case, the magnetic field is assumed to be dominated by its radial component. In the transverse-orientation-dominated (TO) case, the transverse components dominate and are treated as randomly oriented within the transverse plane. These prescriptions describe the dominant magnetic stresses rather than requiring the other field components to vanish. They allow us to retain the Bowers--Liang (BL) anisotropy model and apply the Hinderer tidal method within the spherical framework \citep{1974ApJ...188..657B,2008ApJ...677.1216H}. In the radial-orientation-dominated (RO) case, the magnetic field is assumed to be dominated by its radial component. In the transverse-orientation-dominated (TO) case, the transverse components dominate and are treated as randomly oriented within the transverse plane. These prescriptions describe the dominant magnetic stresses rather than requiring the other field components to vanish. They allow us to retain the Bowers--Liang (BL) anisotropy model and apply the Hinderer tidal method within the spherical framework \citep{1974ApJ...188..657B,2008ApJ...677.1216H}.

The effective radial pressure is
\begin{equation}
P_r=
\begin{cases}
p_r-u_B,&\mathrm{RO},\\
p_r+u_B,&\mathrm{TO},
\end{cases}
\end{equation}
while the effective tangential pressure is $P_t=P_r+\Delta$. The total pressure anisotropy is therefore
\begin{equation}
\Delta=
\begin{cases}
p_t-p_r+2u_B,&\mathrm{RO},\\
p_t-p_r-u_B,&\mathrm{TO}.
\end{cases}
\label{total-anisotropy}
\end{equation}
Thus, $\Delta$ contains both the matter anisotropy and the anisotropic stress produced by the magnetic field.

The total energy--momentum tensor can then be written as
\begin{equation}
T_{\rm eff}^{\mu\nu}=(\epsilon+P_t)u^\mu u^\nu-P_tg^{\mu\nu}+(P_r-P_t)v^\mu v^\nu,
\label{effective-tensor}
\end{equation}
with principal components
\begin{equation}
\begin{aligned}
T^\mu{}_{\nu,\rm RO} &=\mathrm{diag}(\rho+u_B,-p_r+u_B,-p_t-u_B,-p_t-u_B),\\
T^\mu{}_{\nu,\rm TO} &=\mathrm{diag}(\rho+u_B,-p_r-u_B,-p_t,-p_t).
\end{aligned}
\label{principal-tensor}
\end{equation}
For the TO case, the magnetic stresses are averaged equally over the two transverse directions, giving equal angular components of the effective tensor. This prescription does not correspond to a single ordered transverse field.

The stellar background is obtained in the same way as for an ordinary TOV star. Combining $G^\mu{}_\nu=8\pi T^\mu{}_\nu$ with $\nabla_\mu T^{\mu\nu}=0$ gives the modified TOV equations \citep{2021ApJ...922..149D},
\begin{equation}
\frac{dm}{dr}=4\pi\left(\rho+u_B\right)r^2,
\label{dmdr}
\end{equation}
and
\begin{equation}
\frac{dp_r}{dr}=
\begin{cases}
\displaystyle \frac{-(\rho+p_r)\displaystyle\frac{4\pi r^3\left(p_r-u_B\right)+m}{r(r-2m)}+\displaystyle\frac{2\Delta}{r}}{1-\displaystyle\frac{d u_B}{d\rho}\frac{d\rho}{dp_r}}, & \mathrm{RO},\\[14pt]
\displaystyle \frac{-\left(\rho+p_r+u_B\right)\displaystyle\frac{4\pi r^3\left(p_r+u_B\right)+m}{r(r-2m)}+\displaystyle\frac{2\Delta}{r}}{1+\displaystyle\frac{d u_B}{d\rho}\frac{d\rho}{dp_r}}, & \mathrm{TO}.
\end{cases}
\label{dpdr}
\end{equation}

The total pressure anisotropy in Eq.~(\ref{dpdr}) must include both the matter anisotropy and the contribution from the magnetic field. This gives \citep{2021ApJ...922..149D}
\begin{align}
\Delta_{\rm RO} &=\frac{\kappa r^2(\rho+p_r)(\rho+3p_r-2u_B)}{1-2m/r}, \label{anisotropy}\\
\Delta_{\rm TO} &=\frac{\kappa r^2(\rho+p_r+2u_B)(\rho+3p_r+4u_B)}{1-2m/r}. \label{anisotropy-to}
\end{align}
The dimensionless parameter $\kappa$ controls the strength of the pressure anisotropy. We restrict $\kappa$ to positive values because negative values can lead to unphysical pressure or tidal behavior \citep{2019PhRvD..99j4002B}. This restriction does not by itself establish dynamical stability.

In the zero field limit, $u_B\rightarrow0$, the RO and TO expressions become identical and reduce to the original BL model \citep{1974ApJ...188..657B},
\begin{equation}
\Delta=\frac{\kappa r^2(\rho+p_r)(\rho+3p_r)}{1-2m/r}.
\label{zero-field-anisotropy}
\end{equation}
Thus, removing the magnetic field recovers the usual anisotropic BL model, while the standard isotropic TOV equations are recovered when both $B=0$ and $\kappa=0$.

The explicit $r^2$ dependence in Eqs.~(\ref{anisotropy}) and (\ref{anisotropy-to}) also ensures regular behavior at the stellar center. For finite central quantities,
\begin{equation}
\begin{aligned}
\rho(r)&=\rho_c+\mathcal O(r^2),\\
p_r(r)&=p_c+\mathcal O(r^2),\\
m(r)&=\frac{4\pi}{3}\left(\rho_c+u_{B,c}\right)r^3+\mathcal O(r^5),
\end{aligned}
\end{equation}
and therefore
\begin{equation}
\Delta=\mathcal O(r^2),\qquad \frac{2\Delta}{r}=\mathcal O(r).
\end{equation}
The anisotropic term is finite and vanishes at the center, giving $(dp_r/dr)_{r=0}=0$. The adopted form of $\Delta$ therefore preserves the regular central behavior required by the spherical equilibrium equations.

To integrate the modified TOV equations, the radial dependence of the magnetic field strength must also be specified. Since the internal magnetic field distribution of a neutron star remains uncertain, we use a density-dependent field strength profile \citep{1997PhRvL..79.2176B,1998JPhG...24.1647B},
\begin{equation}
B(\rho)=B_s+B_0\left[1-\exp\left(-\eta\left(\frac{\rho}{\rho_0}\right)^\gamma\right)\right],
\label{magnetic field}
\end{equation}
where $B_s$ is the surface magnetic field strength, $B_0$ sets the interior field scale, $\rho_0$ is the saturation density, and $\eta$ and $\gamma$ control the variation of the field with density. Equation~(\ref{magnetic field}) specifies the effective field strength entering the magnetic energy density and stresses; it does not prescribe a unique global magnetic field geometry. The orientation dependence is instead introduced through the RO and TO prescriptions above \citep{2014PhRvD..90f3013C,2021ApJ...922..149D}.

We neglect Landau quantization in the matter EoS and retain the magnetic effects through their contributions to the energy density and stresses \citep{2013NuPhA.898...43S}. With the matter EoS, the anisotropy prescription, and the field strength profile specified, Eqs.~(\ref{dmdr}) and (\ref{dpdr}) can be integrated from a chosen central pressure to obtain the stellar background.

\subsection{Orientation-dependent tidal equations}
\label{subsec:tidal}

Tidal deformability describes the linear response of a neutron star to an external gravitational tidal field,
\begin{equation}
    Q_{ij}=-\lambda \epsilon_{ij},
\end{equation}
where $Q_{ij}$ is the quadrupole moment and $\epsilon_{ij}$ is the static external quadrupolar tidal field. The tidal deformability $\lambda$ is related to the Love number $k_2$ by
\begin{equation}
    \lambda=\frac{2}{3}k_2R_{\rm NS}^{5}
\end{equation}
\citep{2008ApJ...677.1216H}. In GW analysis, we are primarily interested in the dimensionless tidal deformability
\begin{equation}
    \Lambda=\frac{\lambda}{M_{\rm NS}^{5}}.
\end{equation}
Unless otherwise specified, we use ``tidal deformability'' to refer to the dimensionless tidal deformability $\Lambda$ throughout the remainder of this paper.

The Love number $k_2$ is obtained by solving the static, linearized perturbation equations induced by the external tidal field. The perturbed metric is written as
\begin{equation}
    g_{\mu\nu}=g_{\mu\nu}^{(0)}+h_{\mu\nu},
\end{equation}
where $g_{\mu\nu}^{(0)}$ is defined by Eq.~(\ref{metric}). In the Regge--Wheeler gauge, the static, even parity $l=2$ metric perturbation can be written as \citep{1957PhRv..108.1063R,1967ApJ...149..591T}
\begin{equation}
    \begin{aligned}
h_{\alpha\beta}= & \operatorname{diag}\left[e^{-\nu(r)}H_0(r),e^{\lambda(r)}H_2(r),\right.\\&\left.r^2K(r),r^2\sin^2\theta\,K(r)\right]Y_{2m}(\theta,\phi).
    \end{aligned}
\end{equation}
The angular Einstein equations give $H_0=H_2\equiv H$ and relate $K'$ to $H$ and $H'$. The remaining angular equation is then used to eliminate the radial pressure perturbation. Substituting these relations into the difference between the $tt$ and $rr$ equations gives a single second order equation for $H$.

The perturbation of the source terms requires additional care in the present model. For the BL model, $\Delta$ depends explicitly on the metric component $g_{rr}$, and its perturbation therefore contains both the pressure and metric perturbations,
\begin{equation}
    \delta\Delta=\frac{\partial\Delta}{\partial p_r}\delta p_r+\frac{\Delta}{g_{rr}}\delta g_{rr}.
\end{equation}
In addition, the magnetic field strength depends on the matter density. Its perturbation is therefore related to the radial pressure perturbation through
\begin{equation}
    \delta B=\frac{1}{c_s^2}\frac{dB}{d\rho}\,\delta p_r.
\end{equation}
Here, $c_s$ denotes the sound speed. These contributions are included when constructing the perturbed energy--momentum tensor and deriving the second order equation for $H$.

Substituting these source perturbations into the linearized Einstein equations and eliminating $K$ and $\delta p_r$ as described above, we obtain
\begin{equation}
 H''+P_i(r)H'+Q_i(r)H=0,
 \qquad i\in\{\mathrm{RO},\mathrm{TO}\}.
 \label{H}
\end{equation}
The RO and TO prescriptions give different coefficients because both the background stresses and their perturbations depend on the field orientation. For compactness, we define
\begin{equation}
 F=\left(1-\frac{2m}{r}\right)^{-1},\qquad B_\rho=\frac{dB}{d\rho}.
\end{equation}

For the RO case,
\begin{align}
 P_{\rm RO} ={}&\frac{2}{r}+F\left[\frac{2m}{r^2}+4\pi r(p_r-\rho-2u_B)\right],\label{PRO}\\
 Q_{\rm RO}={}&F\left[16\pi(2p_r+\rho+\Delta-u_B)-\frac{6}{r^2}\right.\nonumber\\
 &\left.-\frac{8\pi(1+c_s^{-2})}{\mathcal A_{\rm RO}}(\rho+p_r-2\Delta)\right]\nonumber\\
 &-F^2\left[\frac{2m}{r^2}+8\pi r(p_r-u_B)\right]^2,\label{QRO}\\
 \mathcal A_{\rm RO}={}&-\frac{4\pi c_s^2-BB_\rho}{2\pi c_s^2}\nonumber\\
 &+\frac{\kappa r^3}{2\pi c_s^2(r-2m)}\Big[-2(2\pi+6\pi c_s^2-BB_\rho)(p_r+\rho)\nonumber\\
 &\qquad+(1+c_s^2)\{B^2-4\pi(3p_r+\rho)\}\Big].\label{ARO}
\end{align}

For the TO case,
\begin{align}
 P_{\rm TO}={}&\frac{2}{r}+F\left[\frac{2m}{r^2}+4\pi r(p_r-\rho)\right],\label{PTO}\\
 Q_{\rm TO}={}&F\left[16\pi(2p_r+\rho+\Delta+3u_B)-\frac{6}{r^2}\right]\nonumber\\
 &-F\frac{8\pi}{\mathcal A_{\rm TO}}\left[1+c_s^{-2}+\frac{BB_\rho}{2\pi c_s^2}\right]\nonumber\\
 &\qquad\times(\rho+p_r+2u_B-2\Delta)\nonumber\\
 &-F^2\left[\frac{2m}{r^2}+8\pi r(p_r+u_B)\right]^2,\label{QTO}\\
 \mathcal A_{\rm TO}={}&-\frac{4\pi c_s^2+BB_\rho}{2\pi c_s^2}\nonumber\\
 &+\frac{\kappa r^3}{2\pi c_s^2(r-2m)}\Big[-\{4\pi(1+c_s^2)+2BB_\rho\}\nonumber\\
 &\qquad\times(\rho+3p_r+4u_B)\nonumber\\
 &\quad -\{4\pi(1+3c_s^2)+4BB_\rho\}\nonumber\\
 &\qquad\times(\rho+p_r+2u_B)\Big].\label{ATO}
\end{align}

In the isotropic zero-field limit, $B=0$ and $\kappa=0$, we have $\Delta=0$ and $\mathcal A_i=-2$, and both RO and TO equations reduce to the usual perfect-fluid tidal equation of \citet{2008ApJ...677.1216H}.

Once the background stellar model is obtained, Eq.~(\ref{H}) is integrated outward from the regular central solution $H\propto r^2$. At the stellar surface, we define
\begin{equation}
 y=\frac{RH'(R)}{H(R)},
 \qquad
 C=\frac{M}{R},
\end{equation}
where $M=m(R)$ and $R$ is the stellar radius. Since the surface magnetic field is weak in our models, its stress is neglected in the exterior region, and the interior solution is matched to the standard vacuum solution \citep{2008ApJ...677.1216H}. The Love number is then
\begin{align}
 k_2={}&\frac{8}{5}C^5(1-2C)^2[2-y+2C(y-1)]\nonumber\\
 &\times\Big\{2C[6-3y+3C(5y-8)]\nonumber\\
 &\quad+4C^3[13-11y+C(3y-2)\nonumber\\
 &\qquad+2C^2(1+y)]\nonumber\\
 &\quad+3(1-2C)^2[2-y+2C(y-1)]\nonumber\\
 &\qquad\times\ln(1-2C)\Big\}^{-1}.\label{love-number}
\end{align}

\section{Effects of the EoS, anisotropy, and magnetic fields on stellar structure}
\label{sec:eos}

In this \textbf{section}, we first examine the $M$--$R$ and $M$--$\Lambda$ relations at fixed SLy4 to show the changes caused by the presence of anisotropy and a magnetic field. We then compare the $C$--$\Lambda$ relation across six EoSs to examine whether these changes can be separated from changing the matter EoS. Since $B$ and $\kappa$ are independent model parameters, a departure from the isotropic reference generally contains both magnetic and anisotropic contributions.

\subsection{The mass--radius relation}
\label{subsec:mr}

\begin{figure}[!t]
\centering
\includegraphics[width=\columnwidth]{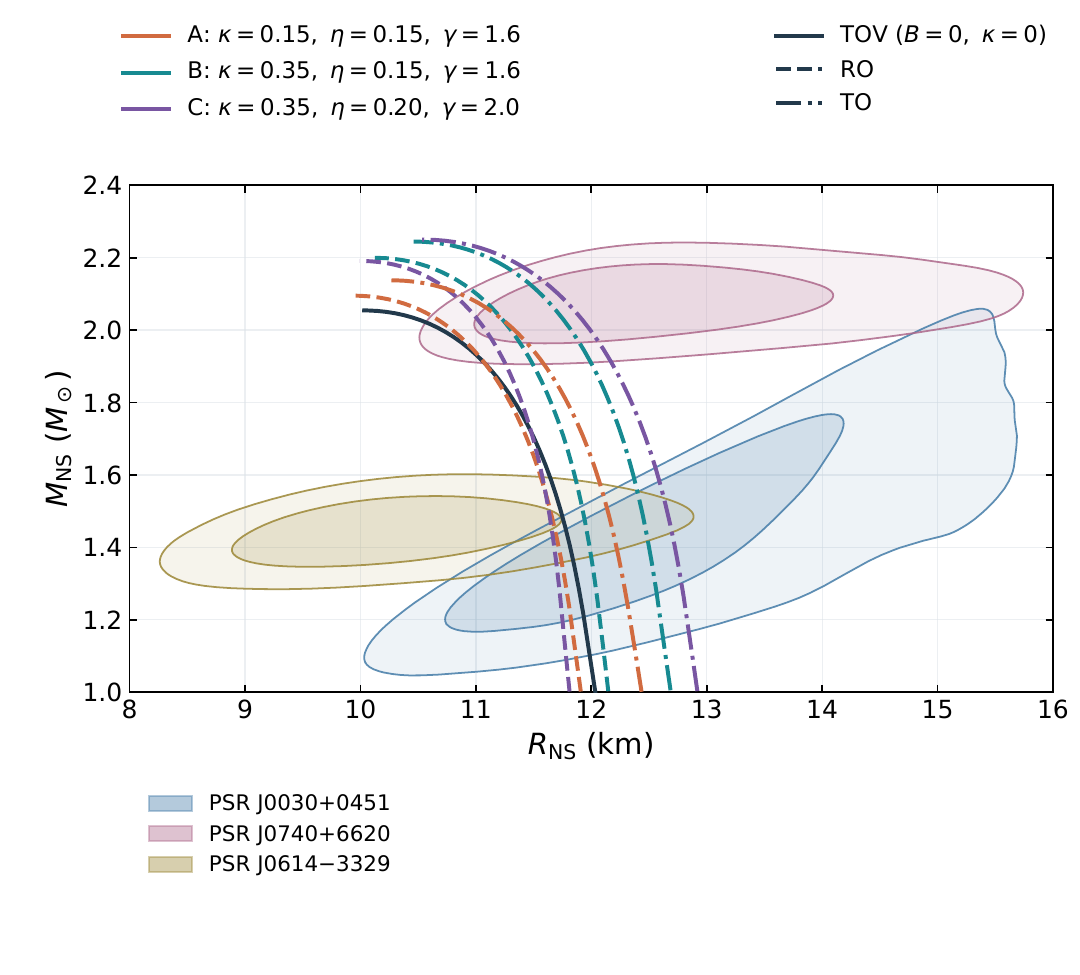}
\caption{\textbf{\boldmath Mass--radius relations for the seven SLy4 configurations described in the text. The solid curve is the isotropic, zero-field TOV reference; dashed and dash-dotted curves denote RO and TO, respectively. Colors distinguish parameter sets A, B, and C. Shaded regions show the published NICER-based mass--radius constraints for PSR J0030+0451, PSR J0740+6620, and PSR J0614$-$3329. Inner and outer contours enclose the 68\% and 95\% credible regions for PSR J0030+0451 and PSR J0614$-$3329, and 68.3\% and 95.4\% for PSR J0740+6620.}}\label{fig:1}
\end{figure}

Since the modification enters through the TOV equations rather than the matter EoS, we use SLy4 as a representative case to illustrate how the modified equilibrium equations affect the macroscopic stellar properties. Although the magnitude of the effect can depend on the EoS, the underlying modification of the stellar structure is common to different EoSs. Varying the central pressure gives the $M$--$R$ sequences in Fig.~\ref{fig:1}. We consider three parameter combinations: $(\kappa,\eta,\gamma)=(0.15,0.15,1.6)$ (A), $(0.35,0.15,1.6)$ (B), and $(0.35,0.20,2.0)$ (C). Each combination is calculated for both RO and TO with $B_0=0.50B_\star$ and $B_s=10^{-5}B_\star$. SLy4 with TOV equation also presents in the figure. Here, we introduce the dimensionless magnetic field parameter $b_0\equiv B_0/B_\star$, where $B_\star=2.87\times10^{-2}\,\mathrm{km^{-1}}$ is the reference magnetic field strength. \textbf{Figure~\ref{fig:1} also shows the observational mass--radius constraints from NICER for PSR J0030+0451, PSR J0740+6620, and PSR J0614$-$3329 \citep{2024ApJ...974..294S, 2025ApJ...995...60M, 2026ApJ..1005..201K}.}

Compared with the isotropic TOV solution, all six modified sequences support a higher maximum mass. The largest mass is $\sim2.05M_\odot$ for TOV and ranges from $\sim2.10M_\odot$ to $\sim2.25M_\odot$ for the modified models. Figure~\ref{fig:1} also shows that the TO sequences generally have larger radii than the corresponding RO sequences at the same mass.

\subsection{The mass--tidal deformability relation}
\label{subsec:mlambda}

\begin{figure}[!t]
\centering
\includegraphics[width=\columnwidth]{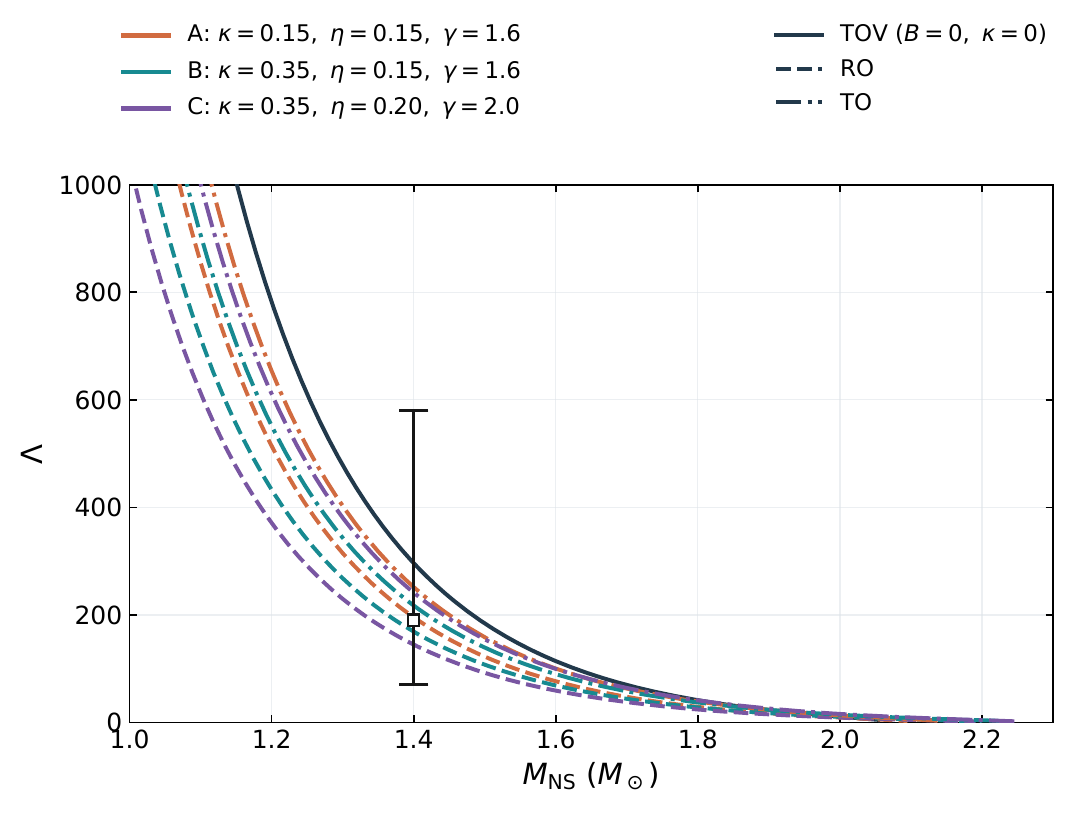}
\caption{\textbf{\boldmath Mass--tidal-deformability relations for the same SLy4 configurations as in Figure~\ref{fig:1}. Solid, dashed, and dash-dotted curves denote the isotropic zero-field TOV reference, RO, and TO, respectively, with colors distinguishing parameter sets A, B, and C. The black square with error bar marks the GW170817 inference $\Lambda_{1.4}=190^{+390}_{-120}$ at 90\% credibility.}}\label{fig:2}
\end{figure}

Figure~\ref{fig:2} shows the $M_{\rm NS}$--$\Lambda$ relations for the different parameter combinations. The modified models give systematically different tidal deformabilities from the isotropic TOV reference, while the separation between the RO and TO sequences generally decreases with increasing mass. \textbf{\boldmath Figure~\ref{fig:2} also shows the GW170817 constraint $\Lambda_{1.4}=190^{+390}_{-120}$ at 90\% credibility \citep{2018PhRvL.121p1101A}, through which all seven curves pass at $M_{\rm NS}=1.4M_\odot$.}

To quantify the overall departure from the TOV result at a fixed mass, we define the RMS fractional deviation of the six modified configurations as
\begin{equation}
\frac{\sigma_\Lambda(M_{\rm NS})}
{\Lambda_{\rm TOV}(M_{\rm NS})}
=\left[\frac{1}{6}\sum_{n=1}^{6}\left(\frac{\Lambda_n(M_{\rm NS})-\Lambda_{\rm TOV}(M_{\rm NS})}{\Lambda_{\rm TOV}(M_{\rm NS})}\right)^2\right]^{1/2}.\label{lambda-rms}
\end{equation}
Here, $\Lambda_n(M_{\rm NS})$ denotes the tidal deformability of the six modified cases. Using the updated tidal equations, this quantity is approximately $0.354$, $0.339$, and $0.310$ at $M_{\rm NS}=1.2M_\odot$, $1.4M_\odot$, and $1.6M_\odot$, respectively. The fractional departure from the isotropic TOV result therefore decreases moderately with increasing mass, although the modified models remain clearly separated from the reference over this mass range. This quantity characterizes the spread of the selected theoretical models and should not be interpreted as an observational distinguishability measure.

\subsection{The compactness--tidal deformability relation}
\label{subsec:universal}

For isotropic neutron stars, the relation between compactness $C=M/R$ and tidal deformability is approximately insensitive to the EoS \citep{2015PhRvD..91l3008Y,2021PhRvD.103f3036G}. We therefore examine how pressure anisotropy and magnetic fields modify the $C$--$\Lambda$ relation.

To separate the effects of pressure anisotropy and magnetic fields from the EoS dependence, we compare each modified model directly with the isotropic TOV model constructed from the same EoS. We perform this paired comparison for SLy2, SLy4, SLy9, APR, DD2, and SFHx, and summarize the magnitude of the departure using
\begin{equation}
 D_{C,i}(\Lambda)=\left[\frac{1}{6}\sum_{e=1}^{6}\left(\frac{C_{e,i}(\Lambda)-C_{e,\rm TOV}(\Lambda)}{C_{e,\rm TOV}(\Lambda)}\right)^2\right]^{1/2},
 \label{cl-rms}
\end{equation}
where $e$ labels the EoS and $i\in\{\mathrm{RO},\mathrm{TO}\}$ denotes the magnetic orientation.

\begin{figure}[!t]
\centering
\includegraphics[width=\columnwidth]{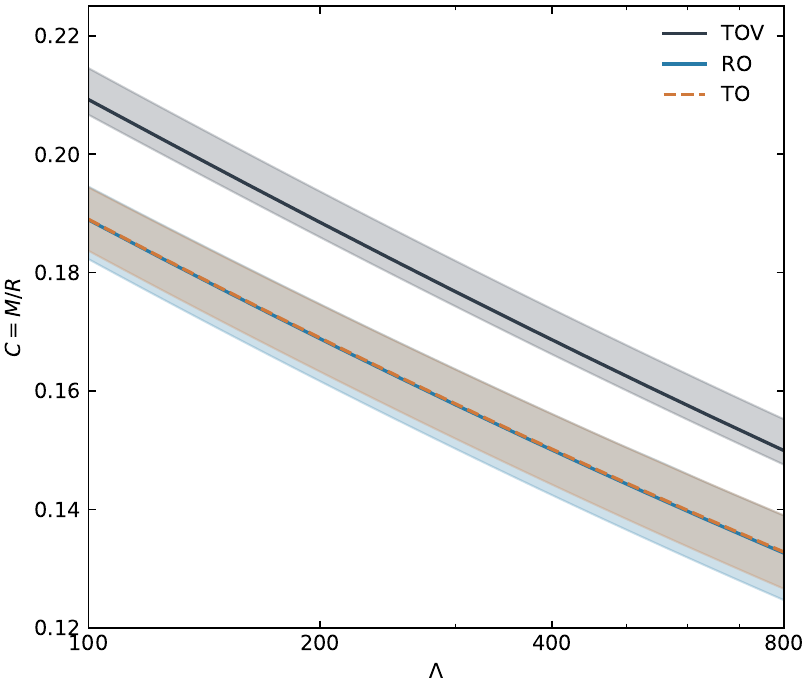}
\caption{
$C$--$\Lambda$ relations for isotropic TOV and modified RO and TO models across six EoSs: SLy2, SLy4, SLy9, APR, DD2, and SFHx. Lines show the median relations, and shaded bands span the minimum and maximum compactness at each tidal deformability. The modified models use $(\kappa,\eta,\gamma,b_0)=(0.35,0.15,1.6,0.5)$. Both modified bands lie below the isotropic band throughout the sampled interval $100\leq\Lambda\leq800$.}\label{fig:universal}
\end{figure}

Figure~\ref{fig:universal} shows the comparison over $100\leq\Lambda\leq800$. For the representative parameter combination $(\kappa,\eta,\gamma,b_0)=(0.35,0.15,1.6,0.5)$, the RMS fractional departures increase moderately with tidal deformability. At $\Lambda=100$, $400$, and $800$, $D_{C,\rm RO}$ is $10.22\%$, $11.78\%$, and $12.41\%$, respectively, while $D_{C,\rm TO}$ is $10.07\%$, $11.50\%$, and $12.06\%$. All paired comparisons show that the modified TOV models have systematically lower compactness than their isotropic counterparts at the same tidal deformability, corresponding to less compact stellar configurations. The RO and TO curves remain relatively close to each other compared with their departures from the corresponding isotropic sequences. The $C$--$\Lambda$ relation is therefore more useful for identifying a departure from the isotropic description than for distinguishing the magnetic orientation.

Future independent measurements of compactness and tidal deformability could test this prediction. A systematic departure from the isotropic TOV relation that is larger than the observational uncertainties and persists across the allowed EoS range would indicate additional internal physics, although it would not uniquely identify magnetic fields or pressure anisotropy. Compactness must therefore be constrained independently rather than inferred from the same $C$--$\Lambda$ relation being tested.

\section{Gravitational-wave distinguishability}
\label{sec:snr}

The tidal deformabilities affect the GW waveform primarily through a mass-weighted combination of $\Lambda_1$ and $\Lambda_2$ at leading post-Newtonian order \citep{2008PhRvD..77b1502F,2010PhRvD..81l3016H,2019PhRvD.100d4003D}. Consequently, both the matter EoS and the modified TOV equations can affect the GW signal through the $M_{\rm NS}$--$\Lambda$ relation. We first specify the fixed-EoS comparison and define an operational waveform-distance criterion. We then use the Fisher and doublet-DALI approximations to estimate the corresponding characteristic SNR scales and assess their validity. Finally, we examine the additional degeneracy introduced when the EoS is allowed to vary.

\subsection{Fixed-EoS comparison and waveform setup}
\label{subsec:fixed-eos-setup}

We first consider the tabulated SLy4 EoS used in Section~\ref{sec:eos}. For each magnetic orientation, the fiducial and reference internal states are
\begin{equation}
\begin{aligned}
\beta_0&=(\kappa,b_0,\eta,\gamma)=(0.35,0.50,0.15,1.6),\\
\beta_{\rm r}&=(0,0,0.15,1.6).
\end{aligned}
\label{internal-endpoints}
\end{equation}
Both states retain the weak surface field, $B_s=10^{13}\,\mathrm G$, so the reference is not strictly a zero-field model. The profile-shape parameters $\eta$ and $\gamma$ are unchanged. RO and TO are treated as separate physical configurations.

To compare these states, we prescribe the internal-parameter path
\begin{equation}
\beta(s)=\beta_0+s(\beta_{\rm r}-\beta_0),
\label{internal-path}
\end{equation}
with the fiducial state at $s=0$ and the reference state at $s=1$. The local expansions are evaluated at $s=0$. Thus, $s$ specifies the prescribed displacement in the four-dimensional internal-parameter space rather than an additional parameter to be fitted.

For the GW templates, we use \texttt{IMRPhenomD\_NRTidalv2} and generated with \texttt{PyCBC} \citep{2019PASP..131b4503B,2024zndo..10473621N,2019PhRvD.100d4003D}. The nuisance-parameter vector is $\psi=(\ln\mathcal M_c,q,t_c,\phi_c,\ln A)$, where $\mathcal M_c=(m_1m_2)^{3/5}/(m_1+m_2)^{1/5}$ and $q=m_2/m_1$ for $m_1\geq m_2$, while time, phase, and amplitude offsets act as $\tilde h\mapsto\tilde h\exp[\delta\ln A+i(2\pi f\delta t_c-\delta\phi_c)]$\textbf{.} Adopting the aLIGO O4-high forecast noise curve \citep{LVK_T2200043}, the noise-weighted inner product is defined as \citep{1992PhRvD..46.5236F,1994PhRvD..49.2658C}
\begin{equation}
(a|b)=4\operatorname{Re}\int_{f_{\min}}^{f_{\rm max}}\frac{\tilde a^*(f)\tilde b(f)}{S_n(f)}\,df,\qquad \|a\|=(a|a)^{1/2},
\label{inner}
\end{equation}
with $f_{\min}=20$ Hz and $f_{\rm max}=\min(2048~\mathrm{Hz},f_{\rm contact})$, where
\begin{equation}
f_{\rm contact}=\frac{1}{\pi}\sqrt{\frac{m_1+m_2}{(R_1+R_2)^3}}.
\label{contact}
\end{equation}
The radii and contact frequency are evaluated at the fiducial state for each orientation and kept fixed throughout the calculation. A zero-noise fiducial $h_+$ waveform, $h_0=h(\psi_0,\beta_0)$, is placed at 40 Mpc, defining the reference SNR $\rho_{\rm ref}=\|h_0\|$ under a single-detector normalization without network or sky averaging.

At fixed component masses, the internal parameters affect the waveform through the stellar tidal deformabilities. Their derivatives therefore satisfy
\begin{equation}
\frac{\partial h}{\partial\beta_i}=\sum_{j=1}^{2}\frac{\partial h}{\partial\Lambda_j}\frac{\partial\Lambda_j}{\partial\beta_i},
\label{internal-chain}
\end{equation}
where $\beta_i$ denotes a component of $\beta=(\kappa,b_0,\eta,\gamma)$ and $\Lambda_j$ is the tidal deformability of star $j$. Along the prescribed internal path,
\begin{equation}
\frac{\partial h}{\partial s}=\sum_i(\beta_{{\rm r},i}-\beta_{0,i})\frac{\partial h}{\partial\beta_i}.
\label{path-chain}
\end{equation}

These derivatives define the local waveform expansion around the fiducial state. Collecting the six parameter offsets into $x=(s,\delta\psi)$, we write $J_a=\partial_a h$ and $H_{ab}=\partial_a\partial_b h$. The linear and quadratic residuals are
\begin{equation}
\begin{aligned}
r_1(x)&=J_a x^a,\\
r_2(x)&=J_a x^a+\frac{1}{2}H_{ab}x^a x^b,
\end{aligned}
\label{doublet-residual}
\end{equation}
corresponding to the Fisher and doublet-DALI approximations, respectively \citep{2014MNRAS.441.1831S,2022ApJ...932..102W}. For zero-noise data and parameter-independent Gaussian noise, the doublet-DALI likelihood is
\begin{equation}
\begin{aligned}
-\ln\frac{\mathcal L_2(x)}{\mathcal L_2(0)}&=\frac{1}{2}\|r_2(x)\|^2\\
&=\frac{1}{2}(J_a|J_b)x^a x^b+\frac{1}{2}(J_a|H_{bc})x^a x^b x^c\\
&\quad+\frac{1}{8}(H_{ab}|H_{cd})x^a x^b x^c x^d.
\end{aligned}
\label{doublet-likelihood}
\end{equation}

To compare the fiducial and reference internal states, we set $s=1$ and profile over the same five nuisance parameters in both approximations,
\begin{equation}
D_{1,\rm ref}=\min_{\delta\psi}\|r_1(1,\delta\psi)\|,\qquad D_{2,\rm ref}=\min_{\delta\psi}\|r_2(1,\delta\psi)\|.
\label{profiled-residual}
\end{equation}
The first minimization is the linear Fisher case, whereas the second retains the quadratic waveform terms. Thus, $D_{1,\rm ref}$ and $D_{2,\rm ref}$ measure the same prescribed displacement at different orders of the local expansion.

Finally, let $D_n(\rho)$ denote the profiled residual norm at SNR $\rho$. An overall amplitude rescaling gives
\begin{equation}
D_n(\rho)=\frac{\rho}{\rho_{\rm ref}}D_{n,\rm ref},
\label{snr-rescaling}
\end{equation}
because the waveform derivatives and residuals scale with amplitude while the optimal nuisance offsets remain unchanged. Defining distinguishability by $D_n(\rho)\geq1$, the corresponding SNR is
\begin{equation}
\rho_{D=1}^{(n)}=\frac{\rho_{\rm ref}}{D_{n,\rm ref}},\qquad n=1,2,
\label{local-distance-scales}
\end{equation}
which gives the SNR required to distinguish the prescribed internal effects.

Table~\ref{tab:table1} summarizes the first- and second-order SNR estimates for four representative binaries, with the smaller component mass listed first. The Fisher scales are approximately $15$--$61$ for RO and $223$--$780$ for TO, whereas doublet-DALI gives approximately $11$--$53$ and $14$--$88$, respectively.  The large first-order TO estimates arise from a partial cancellation of the local responses to $\kappa$ and $b_0$ along the prescribed internal displacement. The quadratic terms substantially change the retained residual and its nuisance-parameter optimum, yielding the smaller doublet-DALI SNR scales in Table~\ref{tab:table1}. This sensitivity to expansion order indicates the importance of nonlinear responses. \citep{2008PhRvD..77d2001V}.

\begin{table*}[t]
\centering
\caption{Characteristic SNR scales from Fisher and doublet-DALI expansions for the fixed-SLy4 internal displacement in Eq.~(\ref{internal-endpoints}). Both estimates profile over the same five nuisance parameters and use the unit-distance definition in Eq.~(\ref{local-distance-scales}). The fiducial SNR is evaluated at 40 Mpc, with RO--TO differences below the displayed precision. These are local diagnostic scales, not validated thresholds for the full internal displacement.}
\label{tab:table1}
\begin{tabular}{lrrrr}
\hline
Mass pair ($M_\odot$) & $1.27+1.46$ & $1.20+1.80$ & $1.40+1.80$ & $1.00+1.20$\\
\hline
$f_{\rm contact}$ RO / TO (Hz) & 1630 / 1530 & 1738 / 1630 & 1805 / 1694 & 1443 / 1352\\
$\rho_{\rm ref}$ & 81.5 & 86.3 & 92.2 & 68.2\\
\hline
Fisher, $\rho_{D=1}^{(1)}$ RO & 31.4 & 38.2 & 60.7 & 15.3\\
Fisher, $\rho_{D=1}^{(1)}$ TO & 312.6 & 299.2 & 223.2 & 779.9\\
Doublet-DALI, $\rho_{D=1}^{(2)}$ RO & 25.2 & 32.5 & 53.2 & 10.9\\
Doublet-DALI, $\rho_{D=1}^{(2)}$ TO & 36.2 & 46.9 & 87.8 & 14.0\\
\hline
\end{tabular}
\end{table*}

\subsection{EoS and internal-parameter degeneracies}
\label{subsec:eos-fisher}

The fixed-EoS SNRs should not be interpreted as independent measurements of the internal parameters. At fixed component masses, the four components of $\beta$ affect the waveform through only two tidal deformabilities, so the results above characterize the prescribed displacement $\beta_0\rightarrow\beta_{\rm r}$ rather than separate constraints on $\kappa$, $b_0$, $\eta$, and $\gamma$. Allowing the EoS to vary introduces additional directions that can compensate these changes through the same tidal observables.

To examine this degeneracy, we adopt the four-parameter piecewise-polytropic representation of \citet{2009PhRvD..79l4032R}, with $\alpha=(\log_{10}p_{1,\rm cgs},\Gamma_1,\Gamma_2,\Gamma_3)=(34.384,3.005,2.988,2.851)$. This set of parameters is adopted because the resulting curve is in close agreement with that of the SLy model. The joint parameter set $\theta=(\psi,\beta,\alpha)$ is analyzed for the $1.27+1.46$ and $1.00+1.20\,M_\odot$ binaries, separately for RO and TO, without additional EoS priors.

For all four cases, the EoS response spans both tidal-deformability directions, allowing local EoS variations to compensate changes in $\kappa$ or $b_0$ while leaving $\Lambda_1$ and $\Lambda_2$ unchanged. Including second waveform derivatives does not remove this compensation: curved EoS directions can also cancel the quadratic tidal response, consistent with direct small-displacement waveform checks. Thus, in the absence of additional physical constraints, the tidal signal alone cannot locally separate changes in $\kappa$ or $b_0$ from changes in the EoS.

\section{Conclusion}
\label{sec:conclusion}

In this paper, we investigate the effects of pressure anisotropy and magnetic fields on neutron star structure and GW signals using modified TOV equations. We use RO and TO through effective magnetic stresses in a spherical model and include the BL model to describe pressure anisotropy. We derive the tidal perturbation equations for both configurations, incorporating perturbations of the magnetic stresses and pressure anisotropy. For the SLy4 EoS, the selected modified sequences support higher maximum masses than the isotropic TOV reference and give systematically different tidal deformabilities at the same mass. For the six modified configurations considered here, the RMS fractional departure in $\Lambda$ from the isotropic reference is approximately $31\%$--$35\%$ over $1.2$--$1.6M_\odot$, with the departure decreasing moderately toward higher masses.

Because changes in the EoS and in the internal stresses can both modify the $M$--$R$ and $M$--$\Lambda$ relations, we also examine the approximately EoS-insensitive $C$--$\Lambda$ relation across six EoSs. At fixed $\Lambda$, the modified models have systematically lower compactness than the corresponding isotropic models. For the representative parameter combination considered here, the paired RMS fractional departures are approximately $10\%$--$12\%$ over $100\leq\Lambda\leq800$. The RO and TO relations remain relatively close compared with their common departure from the isotropic reference. Future independent measurements of compactness and tidal deformability could therefore test for additional internal physics, although the $C$--$\Lambda$ relation alone would not uniquely identify either the magnetic field orientation or the origin of the anisotropy.

From the GW perspective, we estimate characteristic SNR scales at fixed SLy4 using Fisher and doublet-DALI expansions along the prescribed internal-parameter displacement, profiling over the component masses, time, phase, and amplitude. For the four binaries considered here, the Fisher scales are approximately $15$--$61$ for RO and $223$--$780$ for TO, while the second-order estimates are approximately $11$--$53$ and $14$--$88$, respectively. For TO, the $\kappa$ and $b_0$ contributions largely cancel at linear order, yielding a small estimated waveform difference and hence a large Fisher SNR scale, whereas the second-order terms capture nonlinear changes that weaken this cancellation and lower the estimated SNR scale. 

However, allowing the EoS to vary introduces additional degeneracies that limit the ability of GW observations to constrain the internal parameters independently. For the two cases examined with a parameterized EoS, both orientations admit local EoS adjustments that compensate changes in $\kappa$ or $b_0$, including the quadratic tidal response. Therefore, without additional constraints on the EoS, these single-event calculations cannot independently determine the SNR required to measure them. Additional EoS information, independent radius or compactness measurements, or multiple binaries spanning different masses may help break the degeneracy \citep{2015PhRvD..91d3002L}. Reliable constraints on individual internal parameters require further analysis that considers both the EoS and internal parameters together, while accounting for their physical constraints. A complete treatment of the tidal response of strongly magnetized neutron stars would require self-consistent nonspherical magnetic equilibria and the corresponding tidal perturbations. In such configurations, the breaking of spherical symmetry makes the tidal response direction-dependent, requiring a tensorial tidal deformability rather than a single scalar parameter. Similar effects have been studied in rotating neutron stars, where rotation introduces additional tidal Love numbers and couplings between different multipoles \citep{2015PhRvD..91j4018L,2015PhRvD..92l4003P,2017PhRvD..95l4058L}. Extending these methods to magnetized neutron stars would help assess the accuracy and limitations of the effective spherical model adopted here. Future GW observations of neutron star binaries involved events may help disentangle the effects of internal physics from uncertainties in the EoS and provide further insight into neutron star structure.

\begin{acknowledgments}
We acknowledge valuable input from our anonymous referee which improved the original manuscript. We thank Quan Cheng and Guo-Peng Li for helpful discussions.
\end{acknowledgments}

\end{document}